\RequirePackage{fix-cm}

\documentclass[5p,sort&compress]{elsarticle}

\usepackage[utf8]{inputenc}
\usepackage{textcomp}
\usepackage{graphicx}
\usepackage{amsmath,amssymb}
\usepackage{booktabs}
\usepackage{siunitx}
\usepackage{microtype}
\usepackage{flushend}
\usepackage{xurl}
\usepackage[hidelinks]{hyperref}

\date{}
\hypersetup{
  pdftitle={Resistance spot weldability of a 770 MPa TRIP/TWIP medium Mn steel},
  pdfauthor={SR Rogers; TWJ Kwok; P Pant; LN Brewer; D Dye}
}

\journal{Metallurgical and Materials Transactions A}

\begin{document}
\begin{frontmatter}
\title{Resistance spot weldability of a 770 MPa TRIP/TWIP medium Mn steel}

\author[1]{SR Rogers}
\author[1,2]{TWJ Kwok}
\author[3,4]{P Pant}
\author[3]{LN Brewer}
\author[1]{D Dye\corref{cor1}}\ead{ddye@ic.ac.uk}
\cortext[cor1]{Corresponding author}
\address[1]{Department of Materials, Royal School of Mines, Imperial College London, Prince Consort Road, London SW7 2BP, UK}
\address[2]{\textcolor{black}{Singapore Institute of Manufacturing Technology (SIMTech), Agency for Science, Technology and Research (A*STAR), 5 Cleantech Loop, Cleantech Two Block B, Singapore 636732, Republic of Singapore}}
\address[3]{Department of Metallurgical and Materials Engineering, The University of Alabama, Box 870202, Tuscaloosa, AL, 35487-0200, USA}
\address[4]{ArcelorMittal Global Research and Development, 3001 Columbus Drive, East Chicago, IN, 46312, USA}

\begin{abstract}
The resistance spot welding behaviour of a duplex medium-manganese steel was investigated. In the bulk condition this material contains \SI{30}{} vol.\% austenite and \SI{70}{} vol.\% ferrite, enabling it to deform via a combined transformation induced plasticity (TRIP) and twinning induced plasticity (TWIP) mechanism, enabling it to achieve a ductility of over \SI{50}{\percent}, a yield strength of \SI{590}{\mega\pascal} and a UTS of \SI{770}{\mega\pascal}. \SI{1.5}{\milli\meter} thick sheets were spot welded together using conditions as outlined in the VDEh SEP1220-2 standard. It was found that expulsion occurred at currents of \SI{6.2}{\kilo\ampere}, thus giving an $I_{max}$ of \SI{6.0}{\kilo\ampere}. Weld cross-sections show that the hardness increases across the heat affected zone (HAZ), reaching a maximum of approximately \SI{500}{}HV within the fusion zone (FZ). This increase in hardness was due to the formation of martensite during welding, with the finest martensite being formed in the FZ, and increasing in size through the HAZ towards the bulk, corresponding in a decrease in hardness. As a result of the thermal cycle during welding, there was also some elemental re-segregation. Welds produced using a current of \SI{6.0}{\kilo\ampere} were cross-tension tested, reaching a maximum displacement of \SI{11}{\milli\meter}, maximum load of \SI{2.8}{\kilo\newton}, and a maximum failure energy of \SI{15.9}{\kilo\joule}. The alloy presented here thus performs favourably compared with DP600 and DP780 steels.

\end{abstract}

\end{frontmatter}

\section{Introduction}

As the automotive industry continues to face demand for reduced vehicle mass, improved fuel efficiency and improved crashworthiness, new materials are being developed to meet these requirements. Alloys with increased strength and ductility are particularly desirable on account of being able to reduce material thicknesses whilst being able to absorb more energy per unit volume \cite{Kwok_2023,MatlockAHSSOverview,AHSSStrategies}.

The development of advanced high strength steels (AHSS) has resulted from this desire, with different AHSS classes utilising a range of microstructures and deformation mechanisms, and the third-generation of AHSS also balancing improved performance with economic benefits \cite{DSHT,TKCharpyPaper,Kwok_2023,MatlockAHSSOverview,AHSSBook}. One of the most promising third-generation AHSS are medium-manganese steels (\SI{3}{} - \SI{12}{}wt.\%), which combine high strength and ductility with considerable work hardening through the use of retained austenite and the transformation-induced plasticity (TRIP) effect \cite{TKCharpyPaper,Kwok_2023,MatlockAHSSOverview,AHSSStrategies,AHSSBook,McGillMedMnDev,DeCoomanMedMnTRIP,CryoMedMnSteel}.

In order for the automotive industry to adopt new alloys in production, they must maintain their attractive mechanical properties even after manufacturing and joining. Resistance spot welding is the dominant joining process used for automotive sheet-metal structures on account of its low cost, high productivity and ease of automation for high-volume manufacturing. Whilst the microstructures of AHSS are heavily engineered, RSW risks degrading the mechanical properties of these structures due to the local melting and heating of the material \cite{MedMnTRIPRSWReview,MedMnTRIP_RSWXT,PaintBakingHT,POSCOPostWeldHT,IndianRSWMedMn}.

The resistance spot welding behaviour of AHSS and medium-Mn steels has been investigated previously, showing that the thermal cycle can disrupt the ferrite-austenite microstructure. For example, the fusion zone (FZ) and heat affected zone (HAZ) are often found to contain martensite, which is stronger but more brittle than the base material, and thus reducing the alloys mechanical performance \cite{PaintBakingHT,POSCOPostWeldHT,IndianRSWMedMn,RSWDefects_AHSS,PouranvariDPRSW,DP1000CT,SciRepQP980}.

The objective of the current work is to investigate the resistance spot welding behaviour of a novel medium-Mn alloy which utilises the combined TRIP and TWIP (twinning induced plasticity) effect, to establish the mechanisms controlling the mechanical response of spot-welded duplex medium-Mn steel and to assess suitability for automotive spot-welded structures.

\section{Experimental}

\begin{figure}
\centering
\includegraphics[width=\linewidth]{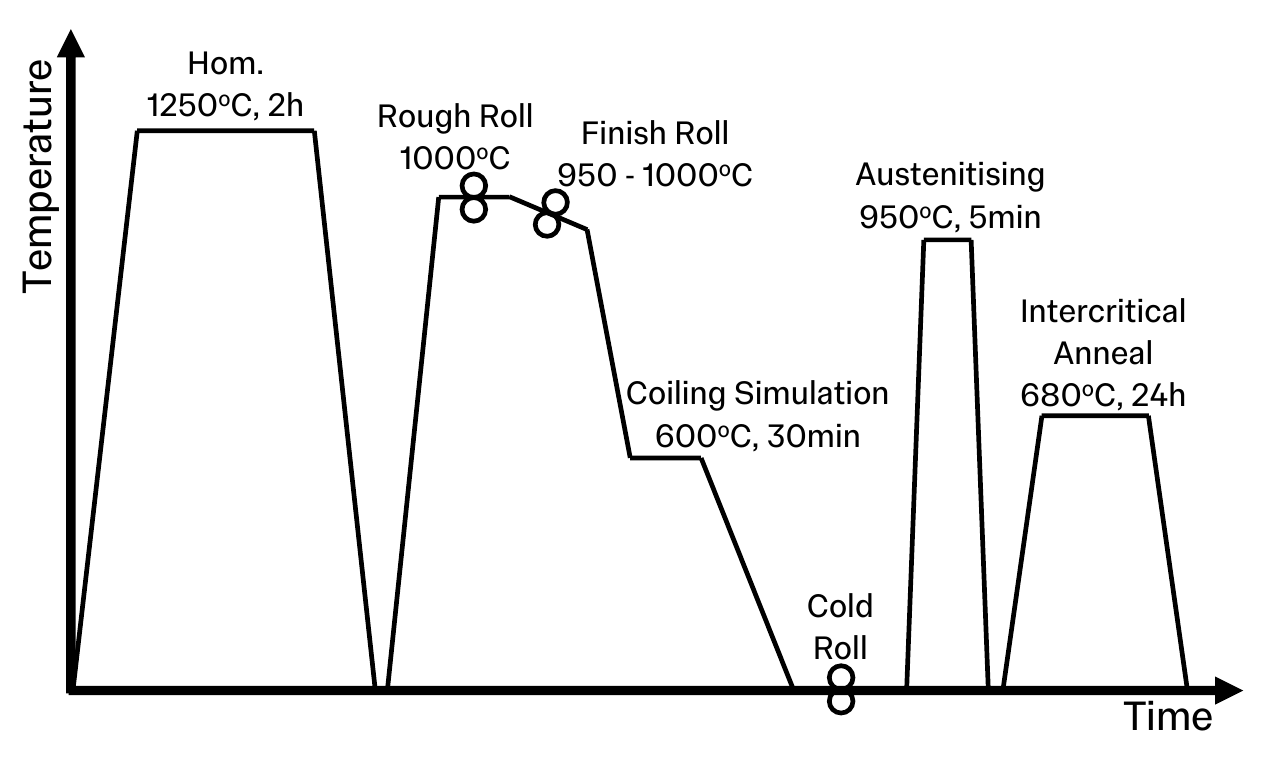}
\caption{Processing diagram to create 1.5 mm strip of the TWIP+TRIP medium Mn steel investigated in this paper.}
\label{ProcessDiagram}
\end{figure}

Steel of nominal composition Fe-6.3Mn-2.2Al-1.0Si-0.22C \cite{Kwok_2023} was produced by vacuum arc melting \SI{400}{\gram} ingots. The cast ingots were homogenised in a vacuum furnace at \SI{1250}{\celsius} for \SI{2}{\hour}. The ingots were then rough rolled from \SI{23}{\milli\meter} to \SI{10}{\milli\meter} at \SI{1000}{\celsius} at approximately 20\% reduction per pass with reheats in between passes. The steel was then rolled from \SI{10}{\milli\meter} to \SI{3}{\milli\meter} between \SI{950}{\celsius} to \SI{1000}{\celsius} in 5 passes. Immediately after the final pass the strip was returned to the furnace and held at \SI{600}{\celsius} for \SI{30}{\minute} before furnace cooling to room temperature. The strip was descaled and cold rolled to final thickness of 1.5 mm. The cold rolled strip was then annealed at \SI{950}{\celsius} for \SI{5}{\minute}, water quenched and intercritically annealed at \SI{680}{\celsius} for \SI{24}{\hour}. The process diagram can be seen in Figure~\ref{ProcessDiagram}.

Resistance spot welding was conducted using a Centerline X-welding gun paired with a Bosch weld controller (model 6000) to control the welding. The F-style Cu-Cr electrode of the type F1-16-20-6, as specified in ISO~5821, were used in the welding. The electrodes were water cooled at a rate of \SI{6.4}{\litre\per\minute}. The squeeze time, weld time, hold time, and electrode force were kept constant at \SI{340}{\milli\second}, \SI{340}{\milli\second}, \SI{250}{\milli\second}, and \SI{4.5}{\kilo\newton} respectively. The weld schedule was selected as per the VDEh SEP1220-2 standard \cite{VDEh1220-2}. Welding was conducted on \SI{30}{\milli\meter} $\times$ \SI{30}{\milli\meter} coupons at different current levels. Afterward, the $I_{max}$ was identified as a current that produced largest nugget diameter without expulsion. At each current, the weld was cross-sectioned to measure the nugget diameter to develop the nugget diameter \textit{vs.} current plot. Further, comprehensive examinations of weld microstructure and hardness testing were performed at $I_{max}$ current (\SI{6.0}{\kilo\ampere}).  Additionally, cross-tension tests were also performed at $I_{max}$ current.

Electron microscopy was performed using a Tescan Clara SEM with Oxford Ultim Max 65 EDS detector and Oxford C-Swift+ EBSD detector.

\begin{table*}[!t]
\begin{center}
\caption{Nominal and measured composition of development steel, with Fe being the balance element.}
\label{CompositionTable}
\begin{tabular}{lcccccccc}

\toprule
\toprule
& \multicolumn{8}{c}{\textbf{Composition / wt.\%}}                                  \\
& \textbf{Fe} & \textbf{Mn}      & \textbf{Al}   & \textbf{Si}   & \textbf{C}   & \textbf{N}    & \textbf{P} & \textbf{S}     \\
\midrule
Nominal              & Bal. & 6.3  &  2.2        & 1.0 & 0.22  & - & - & -  \\
Measured            & Bal. & 6.30  &  2.17 & 0.99   & 0.223    & 0.004   & 0.001 & \textless0.005  \\

\bottomrule
\end{tabular}
\end{center}
\end{table*}

\begin{table*}[!t]
\begin{center}
\caption{Room temperature tensile and Charpy data. The correction and normalisation procedure is discussed in \cite{TKCharpyPaper}.}
\label{MechData}
\begin{tabular}{ccccc}

\toprule
\toprule
\textbf{Yield Strength}    	&	\textbf{UTS}	&	\textbf{Total Elongation}	&	\textbf{2.5 mm Charpy}	&	\textbf{Corrected \& Normalised KV$_{10}$} 	\\
\SI{}{\mega\pascal}		&	\SI{}{\mega\pascal}	&	\SI{}{\percent}	&	\SI{}{\joule}	&	\SI{}{\joule\per\square\centi\meter} \\
\midrule
590	& 770 & 54 & 31.9 & 320 \\

\bottomrule
\end{tabular}
\end{center}
\end{table*}

Sub-sized tensile specimens with gauge dimensions of \SI{19}{\milli\meter} $\times$ \SI{1.5}{\milli\meter} $\times$ \SI{1.5}{\milli\meter}s were obtained from the rolled strip by electric discharge machining with the tensile axis parallel to the rolling direction. Tensile testing was conducted at a nominal strain rate of \SI{e-3}{\per\second} and with a clip-on extensometer which was removed at \SI{10}{\percent} strain. Strain was measured  by the crosshead displacement thereafter.

The medium Mn steel welds were tested for mechanical performance via cross tension test method. The mechanical tests were done on the sample size of \SI{150}{\milli\meter} $\times$ \SI{30}{\milli\meter} at a crosshead speed of \SI{10}{\milli\meter\per\minute}. The mechanical tests were conducted using an MTS servo-hydraulic load frame equipped with a \SI{100}{\kilo\newton} load cell. Three trials were done at $I_{max}$ current (\SI{6.0}{\kilo\ampere}). The load-displacement curve was acquired from the mechanical tests to measure the peak load (maximum force recorded during the tension test) and energy absorbed at the peak load. The failure mode was also reported after the tensile testing. The hardness measurements across the weld were performed using a Clemex microhardness tester by applying a force of \SI{500}{\gram} for a dwell time of \SI{10}{\second} to a Vickers indenter.

\section{Results \& Discussion}

\subsection{Base Material Characterisation}
\begin{figure}
\centering
\includegraphics[width=\linewidth]{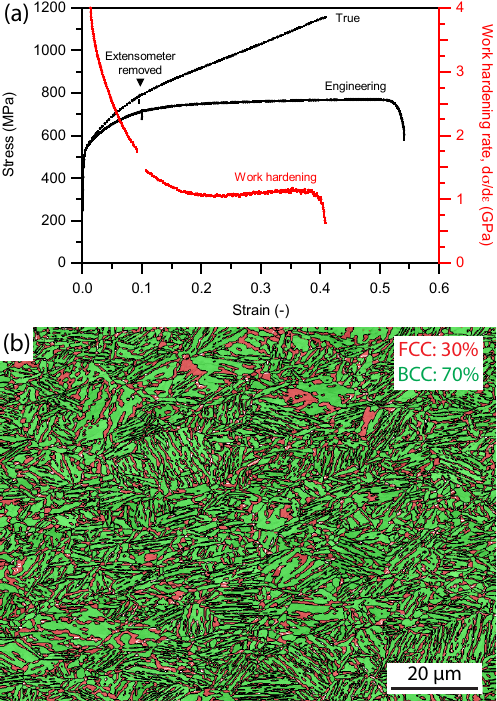}
\caption{(a) Engineering and true tensile curves and work hardening rate of the novel medium Mn steel. (B) EBSD Phase Map and Image Quality (PM$+$IQ) map of the medium Mn steel, red FCC phase is austenite and green BCC phase is ferrite. Black lines indicate high angle grain boundaries ($\geq$\SI{5}{\degree}) and white lines indicate austenite $\Sigma3$ boundaries. }
\label{fig:tensile-and-micro}
\end{figure}

The measured composition for the alloy produced in this project, along with the nominal composition can be seen in Table \ref{CompositionTable}. This alloy is a $\gamma$-$\alpha$ duplex steel, and in its fully processed state, the alloy is found to contain \SI{30}{\percent} (largely reverted) austenite, with \SI{70}{\percent} ferrite (formed from parent martensite) by volume, as measured by EBSD, Figure \ref{fig:tensile-and-micro}(b). The prior austenite grain size is observed to be \SI{10}{\micro\meter} \cite{TKCharpyPaper}. Clear elemental segregation is observed between the austenite and ferrite phases, particularly in regard to Al and Mn, as seen later in Figure \ref{WeldEDX}.

Tensile results for this alloy, rolled down to \SI{1.5}{\milli\meter}, can be seen in Figure \ref{fig:tensile-and-micro}, and alongside \SI{2.5}{\milli\meter} sub-size Charpy results, which have then been corrected and normalised for a \SI{10}{\milli\meter} Charpy specimen, Table \ref{MechData}. The correction and normalisation procedure is discussed in \cite{TKCharpyPaper}. As can be seen from the tensile curve, this alloy is able to reach over \SI{50}{\percent} ductility whilst sustaining an engineering stress of over \SI{700}{\mega\pascal}. Inspection of the true strain curve reveals the remarkable work hardening rate expected of a TR/WIP steel, with the maximum true stress being more than double the yield strength of the material~\cite{TKCharpyPaper}.

\begin{figure*}[t!]
\centering
\includegraphics[width=\linewidth]{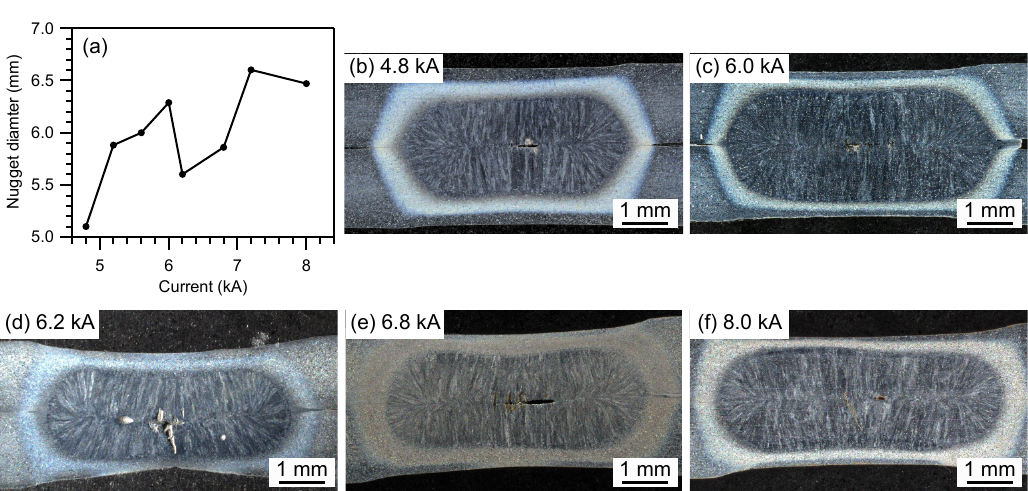}
\caption{(a) Variation of weld nugget diameter with welding current. Selected optical micrographs of the nugget cross-section when welded with (b) \SI{4.8}{\kilo\ampere}, (c) \SI{6.0}{\kilo\ampere}, (d) \SI{6.2}{\kilo\ampere}, (e) \SI{6.8}{\kilo\ampere} and (f) \SI{8.0}{\kilo\ampere}.}
\label{fig:current-nugg-dia-micros}

\vspace{2em}
\centering
\includegraphics[width=\linewidth]{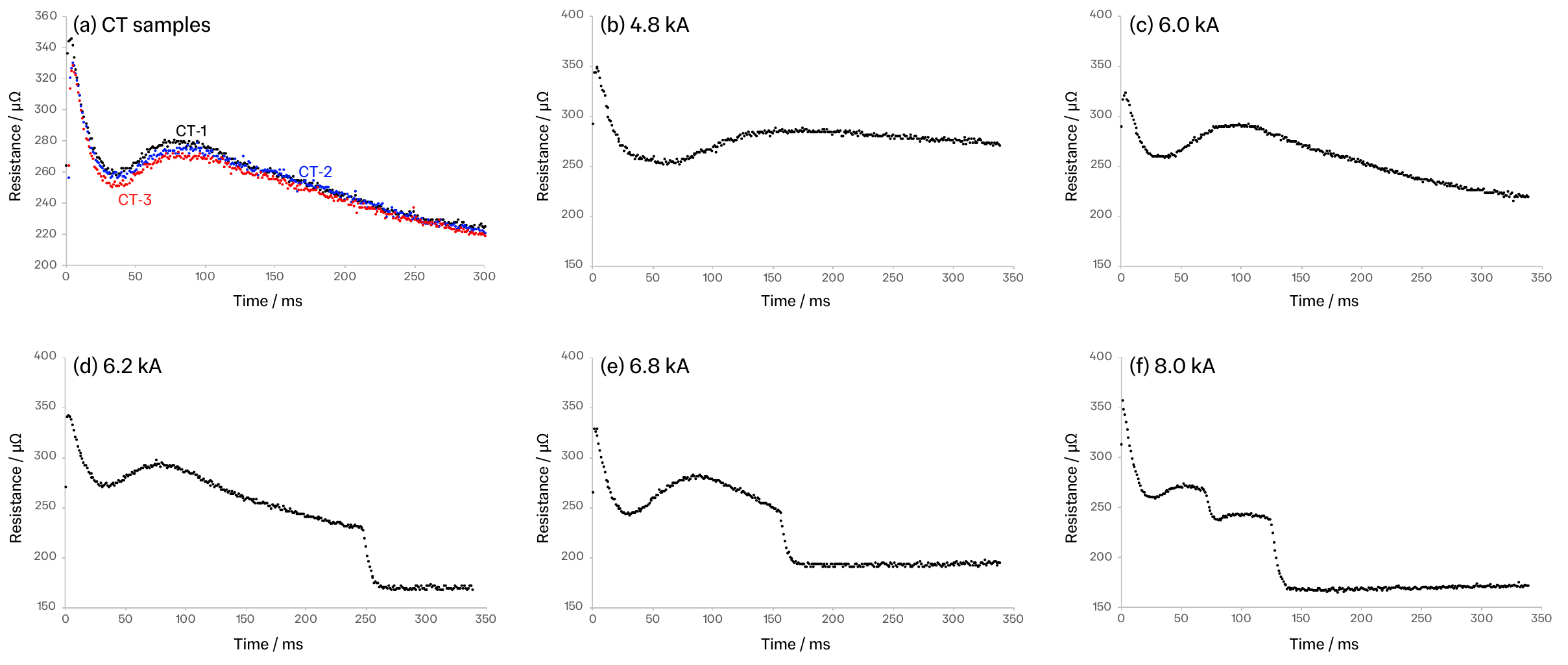}
\caption{Weld resistance and time curves for (a) cross tension samples CT-1, 2 and 3, welded using a current of \SI{6.0}{\kilo\ampere}; and individual samples welded using currents of (b) \SI{4.8}{\kilo\ampere}, (c) \SI{6.0}{\kilo\ampere}, (d) \SI{6.2}{\kilo\ampere}, (e) \SI{6.8}{\kilo\ampere} and (f) \SI{8.0}{\kilo\ampere}. }
\label{WeldRes}
\end{figure*}

\subsection{Resistance Spot Welding}
Initial resistance spot welding trials used a variety of currents in order to determine the optimal welding conditions, as shown in Figure \ref{fig:current-nugg-dia-micros}. At low currents (\textless \SI{6.2}{\kilo\ampere}), the weld nugget diameter increases with increasing current, at a steadily decreasing rate, consistent with behaviour commonly observed in resistance spot welding \cite{PouranvariNuggetSize,DPRSWModelling,SciRepQP980}. A sharp decrease in nugget diameter is seen when the current is increased to \SI{6.2}{\kilo\ampere}. When considered alongside the dynamic resistance curves in Figure \ref{WeldRes}, this drop in nugget diameter is consistent with  material expulsion, which was observed during welding, and is evidenced by the sharp decrease in resistance at ~\SI{250}{\milli\second} \cite{AHSSRSW_similardissimilarwelds,QPTRIP_dissimilar}. Whilst this same behaviour is also observed at a welding current of \SI{6.8}{\kilo\ampere}, a smaller resistance drop during welding is noted, and a larger nugget diameter is seen when comparing to the \SI{6.2}{\kilo\ampere} weld. These differences are suggestive of less material being expelled from the weld. The welds at \SI{6.0}{\kilo\ampere} and \SI{6.8}{\kilo\ampere} show a particular susceptibility to shrinkage porosity, likely linked to the fact that material expulsion occurred, reducing the amount of material in the weld \cite{RSWDefects_AHSS}. Whilst material appears to have also been expelled from the weld made using a current of \SI{8.0}{\kilo\ampere}, the weld nugget diameter is larger than that of the welds formed at \SI{6.0}{\kilo\ampere} and \SI{6.8}{\kilo\ampere}. Across the dynamic resistance curves, as the welding current is increased, the weld nugget formation occurs earlier in the process. At welding currents of \SI{6.0}{\kilo\ampere} and above, expulsion events  occur earlier in the process. In the case of the weld of \SI{8.0}{\kilo\ampere} there appears to be 2 expulsion events, with the former showing a relatively small resistance drop, and thus a smaller volume lost than the latter. This may explain why less internal defects are seen in the \SI{8.0}{\kilo\ampere} weld than the \SI{6.0}{} and \SI{6.8}{\kilo\ampere} welds, and by extension, why the weld nugget diameter is larger for the \SI{8.0}{\kilo\ampere} weld.

\subsection{Microhardness and Microstructure}
\begin{figure}[tbp]
\centering
\includegraphics[width=\linewidth]{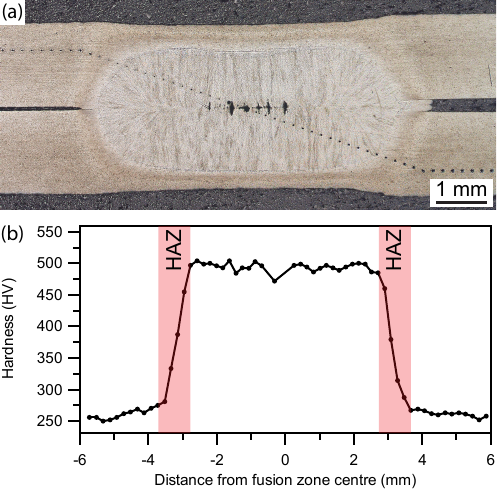}
\caption{(a) Optical micrograph of weld nugget produced with \SI{6.0}{\kilo\ampere} welding current showing location of microhardness indents. (b) Variation of hardness with distance away from the fusion zone, approximate HAZ thickness highlighted in red.}
\label{fig:hardness-distance-micrograph}
\end{figure}

\begin{figure}[tbp]
\centering
\includegraphics[width=\linewidth]{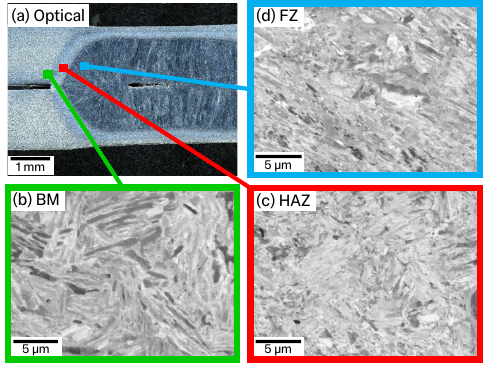}
\caption{Backscattered electron images showing (a) a low magnification reference image at the edge of a weld at \SI{5.2}{\kilo\ampere} and high magnification images of the microstructure in the (b) base metal (BM), (c) heat affected zone (HAZ) and (d) fusion zone (FZ).}
\label{WeldMicros}
\end{figure}

\begin{figure}[tbp]
\centering
\includegraphics[width=\linewidth]{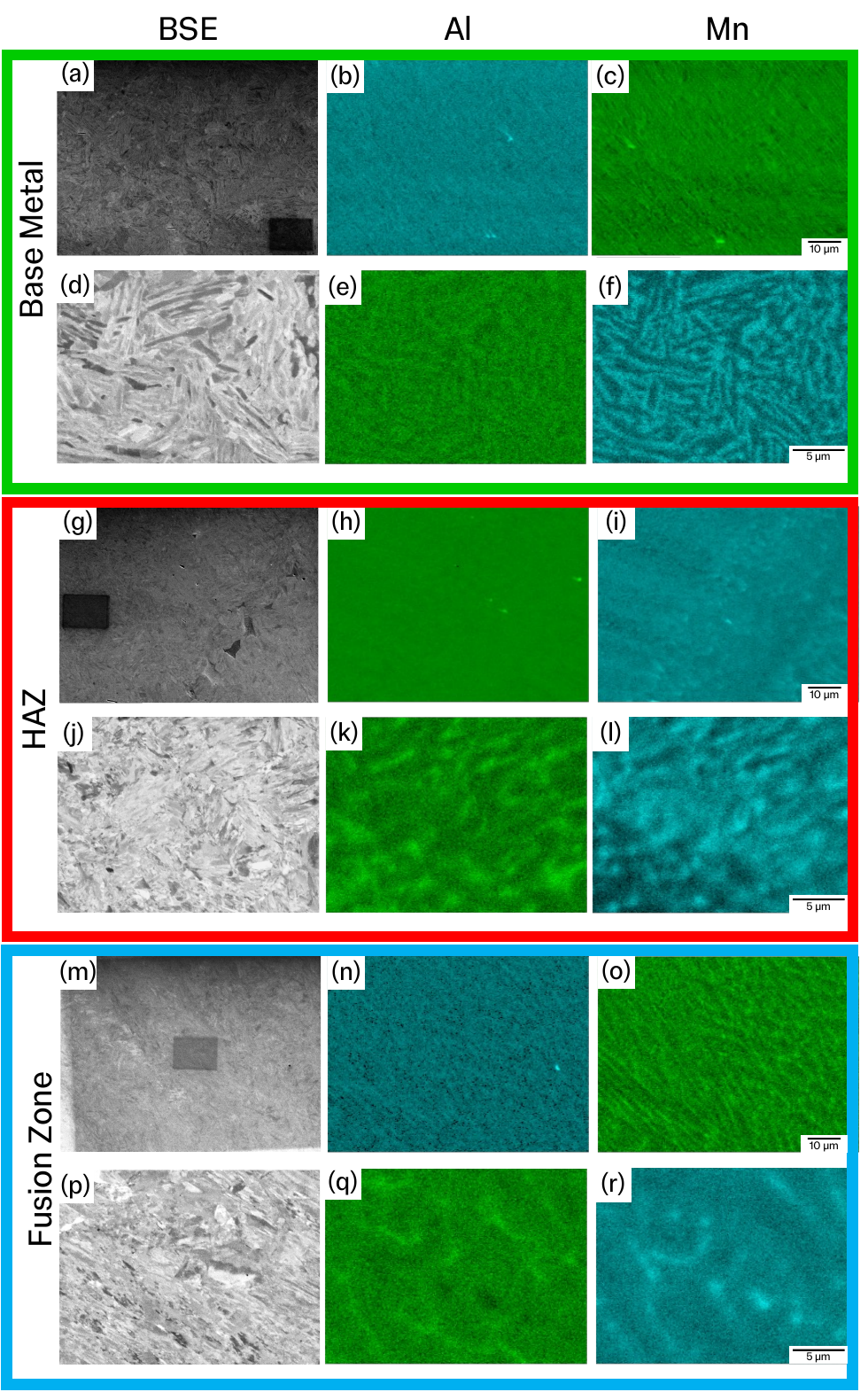}
\caption{High- and low-magnification SEM-EDX images of the key alloying additions for this alloy at various positions within a weld, as shown in Figure \ref{WeldMicros}. Shaded regions in low mag BSE images show where high mag EDX maps and images were taken. Scale bars are consistent for each region observed.}
\label{WeldEDX}
\end{figure}

\begin{figure}[tbp]
\centering
\includegraphics[width=0.9\linewidth]{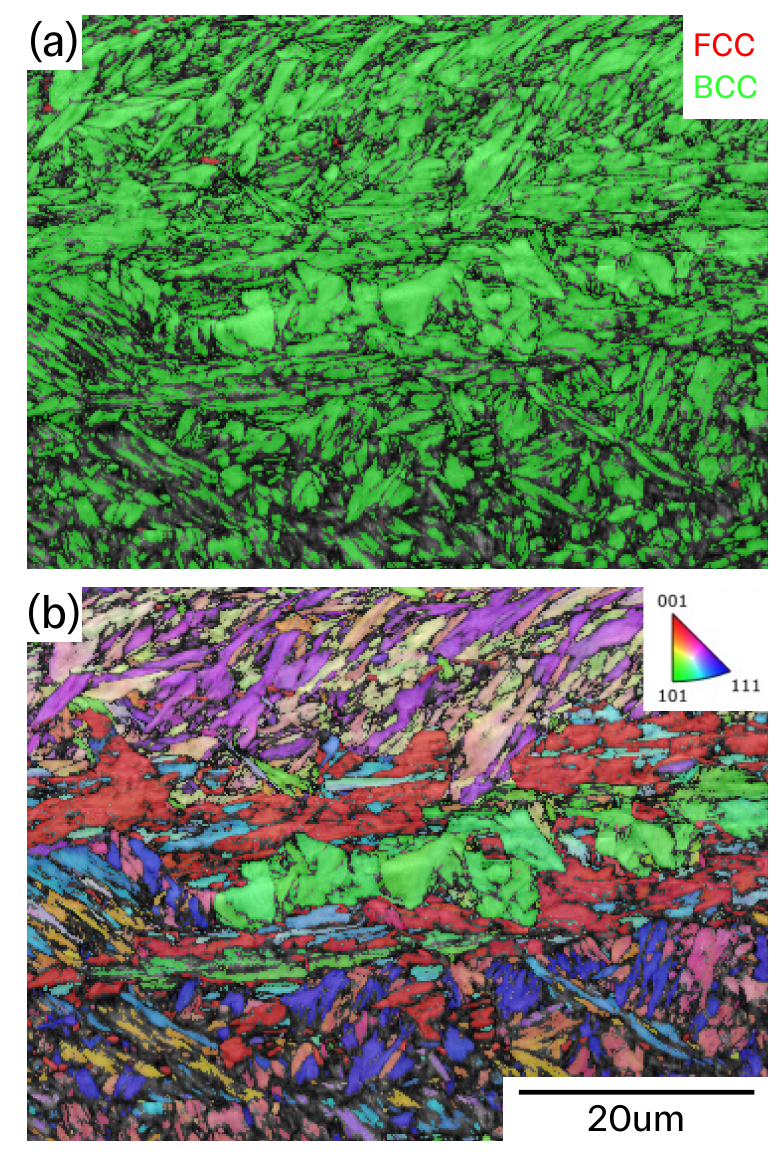}
\caption{EBSD of the fusion zone. (a) Phase map with semi-transparent band contrast overlay, red fcc phase is austenite, green bcc phase is ferrite/martensite. (b) IPF-Z with semi-transparent band contrast overlay.}
\label{fig:ebsd}
\end{figure}

When the hardness across the weld is interrogated, the fusion zone (FZ) is observed to have a considerably higher hardness than the base metal, whilst the hardness of the heat affected zone (HAZ) is observed to gradually increase, Figure \ref{fig:hardness-distance-micrograph}. This change of hardness is related to the microstructure. The fusion zone, having rapidly cooled, forms martensite, which is considerably harder than the base metal austenite + ferrite microstructure. This transformation can be confirmed with EBSD, Figure \ref{fig:ebsd}, where martensite indexes as bcc ferrite. It can be noted that during solidification of the FZ, there is sufficient time for both Mn and Al to segregate to the interdendritic regions, Figure \ref{WeldEDX}.
The HAZ is also observed to have formed martensite; having reached a sufficient temperature to fully transform to austenite, before rapidly cooling. Like the FZ, the lack of clear elemental segregation shows that sufficient time for diffusion took place during welding and the subsequent cooling, Figure \ref{WeldMicros}. The hardness increases linearly from the BM to the FZ across the HAZ, Figure \ref{fig:hardness-distance-micrograph}, despite the HAZ and FZ both being martensitic. This change in hardness is therefore associated with the change in cooling rate and thus lath thickness across the weld, and is also suggestive of a tempering of the martensite, with the amount of softening dependent upon distance from the fusion zone centre. The martensite lath size is also smaller than the austenite and ferrite grain sizes of the BM, resulting in somewhat abrupt increase in hardness from the BM to that of the HAZ, Figures \ref{fig:hardness-distance-micrograph} \& \ref{WeldMicros}.

\subsection{Cross Tension Tests}
\begin{figure}[tbp]
\centering
\includegraphics[width=\linewidth]{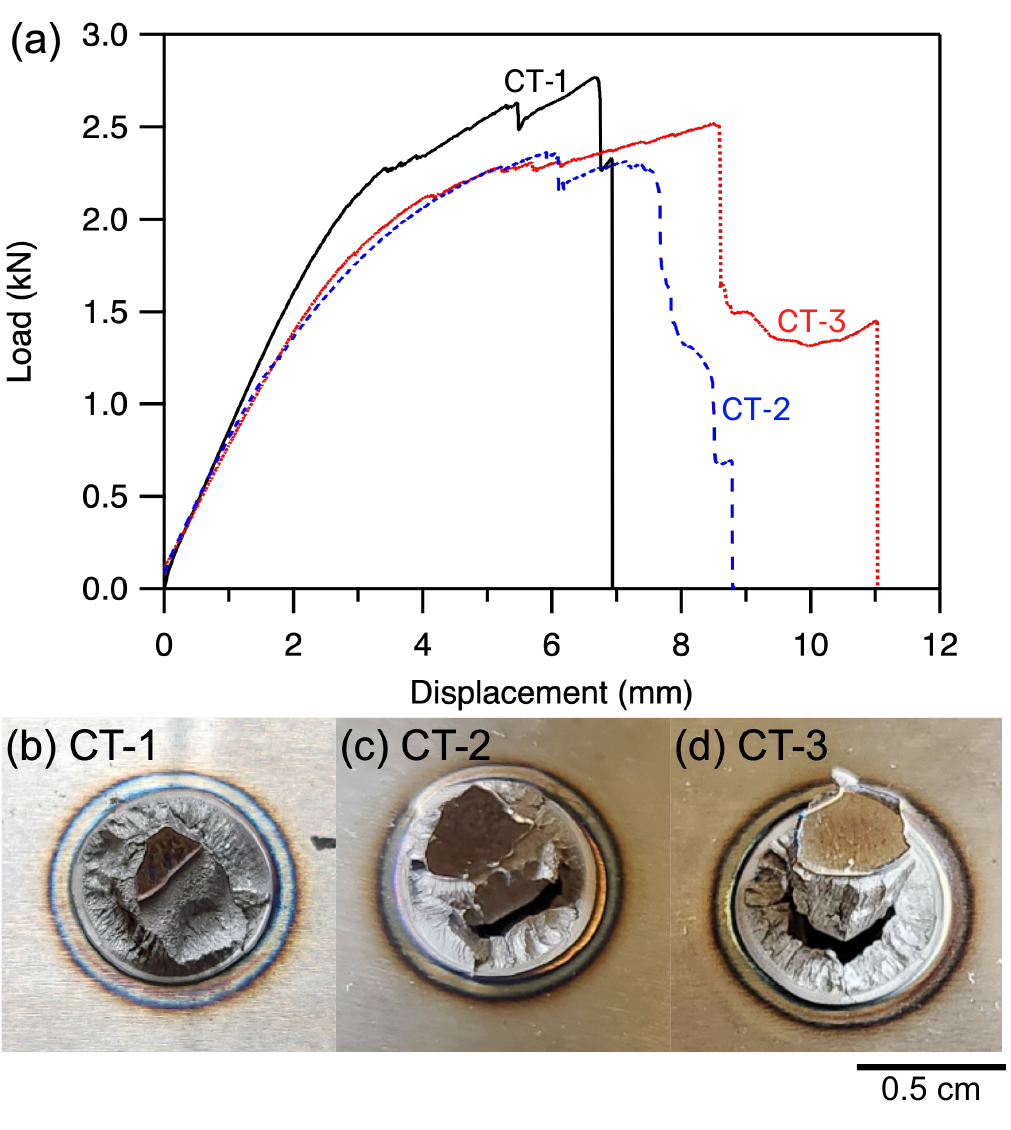}
\caption{(a)~Cross tension load-displacement curves of samples CT-1, 2 and 3. Photographs of post-mortem samples from (b)~CT-1, (c)~CT-2 and (d)~CT-3.}
\label{fig:cross-tension-test-and-macros}
\end{figure}

Despite all 3 cross-tension samples having undergone welding under nominally the same conditions, they show differences in mechanical response, Figure \ref{fig:cross-tension-test-and-macros}.
Test CT-1 shows the highest peak load of \SI{2.8}{\kilo\newton} at a displacement of \SI{6.7}{\milli\meter}, yet shows an abrupt loss in load capability. In contrast, whilst CT-2 and CT-3 show lower peak loads (of \SI{2.4}{\kilo\newton} and \SI{2.5}{\kilo\newton} respectively), they show both an increased total displacement at final failure (\SI{8.8}{\milli\meter} and \SI{11.0}{\milli\meter}) and a more gradual loss in load capability.

The load-displacement curves are inherently linked to the failure mechanisms which took place, as evidenced by the fracture surfaces, Figure \ref{fig:cross-tension-test-and-macros}(b) - (d). Whilst some amount of partial interfacial fracture along or close to the faying surface plane is evident in all three fracture surfaces, the amount to which button pull out has also occurred differs considerably from CT-1 to CT-2 \& CT-3  \cite{WeldFractureModes}. This difference in failure mode is responsible for the differences in load-displacement curves. Whilst test-to-test variation is expected, the difference in behaviour between CT-1 and CT-2 \& CT-3 seems to suggest that other factors may be at play. When the dynamic resistance curves for the three CT samples are interrogated, it can be seen that the peak resistance reached by CT-1 was approximately \SI{15}{\micro\ohm} higher than that of CT-2 and CT-3. This may reflect an increased peak temperature within the weld that has caused sufficient local microstructural differences to have caused the difference in cross-tension response.

The fracture surfaces for both CT-2 and CT-3 show partial button pull out, which is reflected in the load-displacement curve, Figure \ref{fig:cross-tension-test-and-macros}.

\begin{figure}[tbp]
\centering
\includegraphics[width=\linewidth]{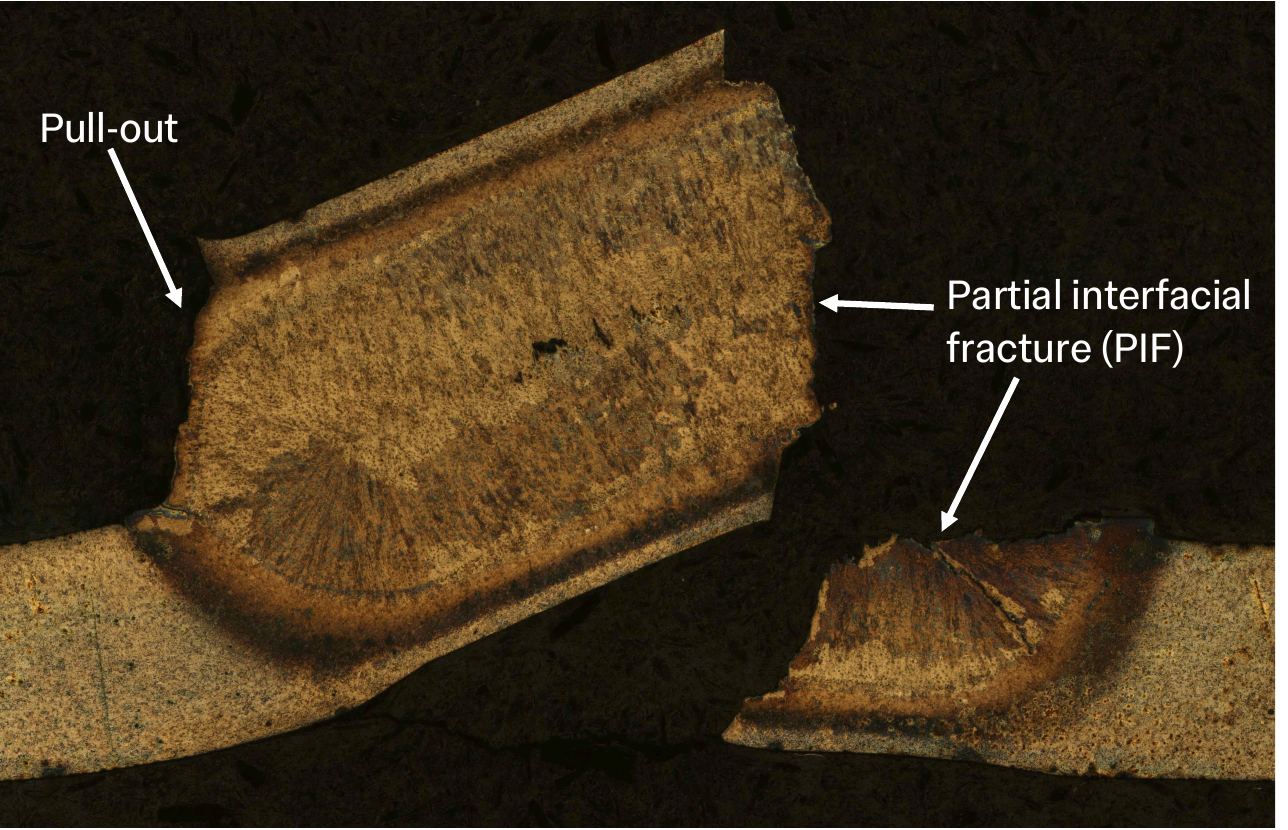}
\caption{Cross section of CT-3, etched using 2.5\% Nital solution.}
\label{CTXS}
\end{figure}

When a cross-section of CT-3 is interrogated, fracture has occurred via two different modes; pull out and partial interfacial fracture, Figure \ref{CTXS}. Given the end-state of the weld itself, the first failure appears to have been the pull-out on the upper right of the weld as it appears in Figure \ref{CTXS}. This is on account of the fracture surface of the partial interfacial fracture on the weld nugget appearing to show a single event, as opposed to two separate events (separate failure events from upper and lower pieces). This initial pull-out would be responsible for the drop in load from \SI{2.5}{\kilo\newton} to \SI{1.6}{\kilo\newton}, Figure \ref{fig:cross-tension-test-and-macros}. Interfacial fracture will next occur during further displacement of the cross-tension test. The small increase in load from a displacement of \SI{10}{\milli\meter} until failure is likely a result of the crack bifurcating and deviating to becoming partial interfacial fracture, since additional energy would be required to grow two cracks simultaneously.

Calculations show the failure energies for the cross-tension test being \SI{13.3}{\kilo\joule} for CT-1, \SI{13.3}{\kilo\joule} for CT-2 and \SI{15.9}{\kilo\joule} for CT-3. These values are comparable to DP600 and DP780 steels as presented by Pouranvari \& Marashi with the same sheet thickness and fusion zone size, despite the alloy in this study having a considerably smaller peak load \cite{PouranvariDPRSW}. Both the DP600 \& DP780 steels are presented to have failed via interfacial fracture at this fusion zone size (\SI{5.8}{\milli\meter}), compared with partial interfacial failure with pull-out seen in some of the tests shown in this work.

If the welding parameters were further optimised (\textit{i.e.} by changing the weld schedule away from the VDEh SEP1220-2 standard) such that a larger fusion zone is formed and thus plugging failure is guaranteed, a subsequent improvement in the mechanical properties of the weld is likely to be observed, as was seen by Pouranvari \& Marashi \cite{PouranvariDPRSW}. For example, double pulse welding has often seen improvements in weld performance of DP steels whilst reducing the welding currents required for a well-bonded weld \cite{DoublePusleWeld_DPSteel_Soomro,DoublePulseWeld_DP980}. Additionally, a post-weld heat treatment could also be used to improve microstructural control and improve properties of the welded region \cite{PaintBakingHT,POSCOPostWeldHT}.

\section{Conclusions}
A novel medium Mn steel (Fe-6.3Mn-2.2Al-1.0Si-0.22C) was developed and processed to produce a dual phase microstructure with approximately 30\% austenite and 70\% ferrite, in addition to having a yield strength of \SI{590}{\mega\pascal} and UTS of \SI{770}{\mega\pascal}. Resistance spot welding investigations were then undertaken, before cross-tensions tests were performed on welds produced using $I_{max}$.
As expected from the literature, as the welding current increased, so too did the nugget diameter. However, a drop in nugget diameter was seen at welding currents between \SI{6.2}{} and \SI{7.0}{\kilo\ampere} on account of material expulsion, as evidenced by the dynamic resistance curves. The $I_{max}$ was therefore determined to be \SI{6.0}{\kilo\ampere}.

The hardness of the base metal was approximately \SI{260}{}HV, whilst that of the fusion zone was approximately \SI{500}{}HV. This difference in hardness is a result of the fusion zone being martensitic, and whilst the HAZ also contains martensite, the martensite laths in the HAZ are larger than those in the fusion zone. Additionally, the martensite within the HAZ have also been slightly tempered, resulting in the decreasing hardness from the fusion zone to the base metal, as evidenced by diffusion between the austenite and ferrite phases, most notably of aluminium and manganese.

Three cross-tension tests were performed, with all samples being produced using the $I_{max}$ of \SI{6.0}{\kilo\ampere}. The maximum loads observed were \SI{2.8}{}, \SI{2.4}{} and \SI{2.5}{\kilo\newton}, the maximum displacements observed were \SI{6.7}{}, \SI{8.8}{} and \SI{11.0}{\milli\meter} and the failure energies were \SI{13.3}{}, \SI{13.3}{} and \SI{15.9}{\kilo\joule}, respectively. The failure energies observed were comparable with those for DP600 and DP780 of the same thickness and fusion zone size \cite{PouranvariDPRSW}. All three samples showed some level of partial interfacial fracture, whilst tests CT-2 and CT-3 also evidenced partial pull-out, which resulted in their increased maximum displacement values.

Whilst this alloy appears to perform favourably when compared with DP600 and DP780 steels, further improvements could be made through the further optimisation of welding parameters, or the use of a post-weld heat treatment.

\section*{Acknowledgements}
TWJK gratefully acknowledges the provision of a studentship from A*STAR, Singapore.

\section*{Conflict of interest}
The authors declare that they have no conflict of interest.

\bigskip

\renewcommand{\bibfont}{\fontsize{8}{9.2}\selectfont}
\setlength{\bibsep}{0pt}
\bibliographystyle{elsarticle-num-condensed}
\bibliography{references}

@misc{VDEh1220-2,
  author = {{Stahlinstitut VDEh}},
  howpublished = {Standard},
  month = {November},
  title = {{VDEh SEP1220-2}},
  year = {2024}
}

@article{IndianRSWMedMn,
  author = {Jain, V.K.S. and Sarma, V.S. and Amirthalingam, M.},
  journal = {Journal of Manufacturing Processes},
  pages = {1405-1418},
  title = {Resistance spot welding behaviour of novel medium manganese ({M}-{M}n) steels - Role of welding parameters on weld microstructure and mechanical properties},
  volume = {101},
  year = {2023}
}

@article{POSCOPostWeldHT,
  author = {Park, G. and Uhm, S. and Lee, C.},
  journal = {Materials Science and Engineering A},
  month = {May},
  pages = {139477},
  title = {Effects of in-situ post-weld heat treatment on the microstructure and mechanical properties of the coarse-grained heat-affected zone in a resistance spot weld in medium {M}n {TRIP} steel},
  volume = {788},
  year = {2020}
}

@article{PaintBakingHT,
  author = {Park, G. and Kim, K. and Uhm, S. and Lee, C.},
  journal = {Materials Science and Engineering A},
  pages = {138401},
  title = {Remarkable improvement in resistance spot weldability of medium-{M}n {TRIP} steel by paint-baking heat treatment},
  volume = {766},
  year = {2019}
}

@article{MedMnTRIP_RSWXT,
  author = {Park, G. and Kim, K. and Uhm, S. and Lee, C.},
  journal = {Materials Science and Engineering A},
  pages = {206-216},
  title = {A comparison of cross-tension properties and fracture behavior between similar and dissimilar resistance spot-weldments in medium-{M}n {TRIP} steel},
  volume = {752},
  year = {2019}
}

@article{MedMnTRIPRSWReview,
  author = {Park, G. and Uhm, S. and Lee, C.},
  journal = {Journal of Welding and Joining},
  number = {3},
  pages = {239-245},
  title = {Review on the Resistance Spot Weldability of Medium-{M}n {TRIP} steel},
  volume = {39},
  year = {2021}
}

@article{CryoMedMnSteel,
  author = {Yu, S. and Deng, Y.G. and Tao, Z. and Misra, R.D.K. and Yang, Y.P.},
  journal = {Journal of Materials Research and Technology},
  pages = {1245-1255},
  title = {Effects of intercritical annealing time on microstructure, tensile properties, and cryogenic toughness of newly designed ultra-low {C} low {N}i {M}edium-{M}n steel},
  volume = {32},
  year = {2024}
}

@article{DeCoomanMedMnTRIP,
  author = {Lee, S. and De Cooman, B.C.},
  journal = {Metallurgical and Materials Transactions A},
  month = {November},
  pages = {5018-5024},
  title = {On the Selection of the Optimal Intercritical Annealing Temperature for Medium {M}n {TRIP} Steel},
  volume = {44A},
  year = {2013}
}

@article{McGillMedMnDev,
  author = {Aydin, H. and Essadiqi, E. and Jung, I.-H. and Yue, S.},
  journal = {Materials Science and Engineering A},
  pages = {501-508},
  title = {Development of 3rd generation {AHSS} with medium {Mn} content alloying compositions},
  volume = {564},
  year = {2013}
}

@book{AHSSBook,
  author = {Fonstein, N.},
  publisher = {Springer},
  title = {Advanced High Strength Sheet Steels},
  year = {2015}
}

@article{AHSSStrategies,
  author = {De Moor, E. and Gibbs, P.J. and Speer, J.G. and Matlock, D.K.},
  journal = {AIST Transactions},
  month = {November},
  number = {3},
  pages = {133-144},
  title = {Strategies for Third-Generation Advanced High-Strength Steel Development},
  volume = {7},
  year = {2010}
}

@article{MatlockAHSSOverview,
  author = {Matlock, D.K. and Speer, J.G. and De Moor, E. and Gibbs, P.J.},
  journal = {JESTECH},
  number = {1},
  pages = {1-12},
  title = {RECENT DEVELOPMENTS IN ADVANCED HIGH STRENGTH SHEET STEELS FOR AUTOMOTIVE APPLICATIONS: AN OVERVIEW},
  volume = {15},
  year = {2012}
}

@article{DSHT,
  author = {Qu, H. and Michal, G.M. and Heuer, A.H.},
  journal = {Metallurgical and Materials Transactions A},
  month = {October},
  pages = {4450-4453},
  title = {A 3rd Generation Advanced High-Strength Steel ({AHSS}) Produced by Dual Stabilization Heat Treatment ({DSHT})},
  volume = {44A},
  year = {2013}
}

@article{DoublePusleWeld_DPSteel_Soomro,
  author = {Soomro, Imtiaz Ali and Pedapati, Srinivasa Rao and Awang, Mokhtar},
  journal = {Materials},
  number = {4},
  pages = {802},
  title = {Double Pulse Resistance Spot Welding of Dual Phase Steel: Parametric Study on Microstructure, Failure Mode and Low Dynamic Tensile Shear Properties},
  volume = {14},
  year = {2021}
}

@article{DoublePulseWeld_DP980,
  author = {Chen, Xuefei and Li, Zhengxian and Yang, Dapeng and Wang, Yuqian and Yi, Hongliang and Xie, Guangming},
  journal = {Journal of Materials Research and Technology},
  pages = {4475-4487},
  title = {Achieving excellent properties of resistance spot welded 2{GP}a-grade press hardened steel and galvanized {DP}980 steel via double-pulse},
  volume = {28},
  year = {2024}
}

@article{DP1000CT,
  author = {Chabok, A. and van der Aa, E. and De Hosson, J.T.M. and Pei, Y.T.},
  journal = {Materials and Design},
  pages = {171-182},
  title = {Mechanical behavior and failure mechanism of resistance spot welded {DP}1000 dual phase steel},
  volume = {124},
  year = {2017}
}

@misc{WeldFractureModes,
  author = {{World Steel Association}},
  howpublished = {Online},
  url = {https://ahssinsights.org/joining/resistance-welding-processes/resistance-spot-welding/rsw-joint-performance-testing/rsw-weld-testing-fracture-modes/},
  title = {Weld Testing and Fracture Modes},
  year = {2024}
}

@article{RSWDefects_AHSS,
  author = {Wan, X. and Wang, Y. and Fang, C.},
  journal = {ISIJ International},
  number = {8},
  pages = {1883-1889},
  title = {Welding Defects Occurrence and Their Effects on Weld Quality in Resistance Spot Welding of {AHSS} Steel},
  volume = {4},
  year = {2014}
}

@article{AHSSRSW_similardissimilarwelds,
  author = {Wei, S.T. and Lv, D. and Liu, R.D. and Lin, L. and Xu, R.J. and Guo, J.Y. and Wang, K.Q.},
  journal = {Science and Technology of Welding and Joining},
  number = {5},
  pages = {427-435},
  title = {Similar and dissimilar resistance spot welding of advanced high strength steels: welding and heat treatment procedures, structure and mechanical properties},
  volume = {19},
  year = {2014}
}

@article{DPRSWModelling,
  author = {Wan, X. and Wang, Y. and Zhang, P.},
  journal = {Journal of Materials Processing Technology},
  pages = {2723-2729},
  title = {Modelling the effect of welding current on resistance spot welding of {DP}600 steel},
  volume = {214},
  year = {2014}
}

@article{PouranvariDPRSW,
  author = {M. Pouranvari and S.P.H. Marashi},
  journal = {Science and Technology of Welding and Joining},
  number = {2},
  pages = {149-155},
  title = {Key factors influencing mechanical performance of dual phase steel resistance spot welds},
  volume = {15},
  year = {2010}
}

@article{PouranvariNuggetSize,
  author = {Pouranvari, M. and Asgari, H.R. and Mosavizadch, S.M. and Marashi, P.H. and Goodarzi, M.},
  journal = {Science and Technology of Welding and Joining},
  number = {3},
  pages = {217-225},
  title = {Effect of weld nugget size on overload failure mode of resistance spot welds},
  volume = {12},
  year = {2007}
}

@article{QPTRIP_dissimilar,
  author = {Spena, Pasquale Russo and De Maddis, Manuela and D'Antonio, Gianluca and Lombardi, Franco},
  journal = {Metals},
  number = {11},
  pages = {270},
  title = {Weldability and Monitoring of Resistance Spot Welding of {Q\&P} and {TRIP} Steels},
  volume = {6},
  year = {2016}
}

@article{SciRepQP980,
  author = {Feizollahi, Vahid and Bahmani, Ali and Nadimi, Nima and Salmani, Mohammad Reza and Pouranvari, Majid and Park, Yeong-Do and  Ashiri, Rouholah},
  journal = {Scientific Reports},
  pages = {30012},
  title = {Factors affecting weld quality in resistance spot welding of advanced high strength steels},
  volume = {15},
  year = {2025}
}

@article{TKCharpyPaper,
  author = {Kwok, T.W.J. and Worsnop, F.F. and Douglas, J.O. and Dye, D.},
  journal = {Metallurgical and Materials Transactions A},
  pages = {4128-4137},
  title = {Carbon in Solution and the {Charpy} Impact Performance of Medium {M}n Steels},
  volume = {54A},
  year = {2023}
}

@article{Kwok_2023,
  author = {Kwok, T.W.J. and Dye, D.},
  doi = {10.1080/09506608.2023.2199617},
  issn = {1743-2804},
  journal = {International Materials Reviews},
  month = nov,
  number = {8},
  pages = {1098--1134},
  publisher = {SAGE Publications},
  title = {A review of the processing, microstructure and property relationships in medium {M}n steels},
  url = {http://dx.doi.org/10.1080/09506608.2023.2199617},
  volume = {68},
  year = {2023}
}

\end{document}